# Capabilities and limits of AI agents in optical research

**Wenhao Li[1,2,3,†], Yuang Pan[1,2,3,†,*], Jincheng Mi[1,2,3,†], Shuxing Yang[1,2,3], Junyao Wu[1,2,3], Hongsheng Chen[1,2,3,*], Jiaqi Cai[4,5,*] & Yihao Yang[1,2,3,*]**

[1]Interdisciplinary Center for Quantum Information, State Key Laboratory of Extreme Photonics and Instrumentation, ZJU-Hangzhou Global Scientific and Technological Innovation Center, Zhejiang University, Hangzhou 310000, China.

[2]International Joint Innovation Center, The Electromagnetics Academy at Zhejiang University, Zhejiang University, Haining 314400, China.

[3]Key Laboratory of Advanced Micro/Nano Electronic Devices & Smart Systems of Zhejiang, Jinhua Institute of Zhejiang University, Zhejiang University, Jinhua 321000, China.

[4]Hefei National Laboratory, University of Science and Technology of China, Hefei 230088, China.

[5]Shanghai Research Center for Quantum Science, University of Science and Technology of China, Shanghai 201315, China.

[†]These authors contributed equally: Wenhao Li, Yuang Pan, Jincheng Mi.

[*]e-mail: panyuang@zju.edu.cn; hansomchen@zju.edu.cn; jiaqi.cai@hfnl.cn; yangyihao@zju.edu.cn

## Abstract

Artificial intelligence (AI) is increasingly used to design optical devices, reconstruct images and control experiments. AI agents raise the prospect of a more fundamental change in optical research, from automating individual tasks to conducting scientific investigations autonomously. However, the scope and reliability of such autonomy remain poorly understood. Here we introduce Maxwell’s Final Exam, an open-source benchmark that enables, to our knowledge, the first field-wide assessment of the capabilities and limits of AI agents in optical research. We evaluate ten AI agent systems on 40 research problems drawn from published studies across eight major areas of optics, independently verifying each submission. The best-performing agent solves 60% of the problems, including challenging tasks that previously required substantial specialist expertise. Remarkably, it also proposes a new topological photonic-crystal fibre design that reduces simulated confinement loss by a factor of 9.2 without enlarging the cladding. Yet success rates across all agents are nearly three times as high for system configuration and optimization (45.0%) as for physical modelling and prediction (15.7%). Nearly half (47.9%) of submissions meeting their primary optical targets fail independent verification, and changes in operating conditions reverse the relative performance of up to 57% of comparable design pairs. Maxwell’s Final Exam provides a quantitative basis for rethinking the division of labour between humans and AI in optics and a common benchmark to guide the development of future scientific AI agents.

# Introduction

Artificial intelligence (AI) is now widely used in optical research. Neural networks can predict the electromagnetic response of complex nanostructures,[1–3] reconstruct images from incomplete measurements[4–6] and control the dynamics of nonlinear optical systems.[7–9] Inverse design techniques have helped discover photonic structures that would have been difficult to conceive by conventional means.[10–12] These advances have considerably broadened the range of optical problems researchers can address. In most applications, however, researchers themselves formulate the physical problem, choose the methods of investigation and determine how the results of one calculation should inform the next.

AI agents based on large language models could bring a deeper shift in how optical research is conducted. Given a scientific objective, an agent can formulate a physical model, write and run numerical code, interpret the results and revise its approach as the investigation proceeds.[13–17] In designing a photonic-crystal fibre, for example, an agent can identify a mechanism for optical confinement, translate it into a fibre geometry, refine the structure beyond standard design ansatzes and devise numerical tests to establish the origin of the confined mode. As such agents take on increasingly complex investigations, it becomes essential to understand the limits of their autonomous competence and where human physical insight remains decisive.

Optics is a particularly rich setting for examining the scope and limits of autonomous scientific research. Within the common framework of electromagnetic theory, it encompasses phenomena ranging from the excitation of localized resonances in individual nanostructures to the propagation of light through complex optical systems. Many of these problems admit stringent, independent tests of both the predicted optical response and the underlying physical model. Recent studies have demonstrated autonomous design in several branches of photonics,[18–20] and benchmarks have been developed to assess AI capabilities in photonic circuit design, computational imaging and other specialized tasks.[21–23] Optical problems also feature in broader evaluations of scientific agents, such as Terminal-Bench-Science.[24] Related benchmarks built on the Harbor framework[25] assess agents on command-line software tasks (Terminal-Bench)[26] and on quantum-engineering workflows (QIQCBench),[27] where a virtual laboratory with hidden device parameters lets the grader recompute each result from the experiments the agent actually ran. Yet success in one class of optical problems can be a poor guide to performance in another. Optimizing a system of many optical elements with a well-established propagation model may demand less physical insight than accounting for the response of a single nanostructure. For optical researchers, charting these boundaries is essential to deciding which investigations can be entrusted to AI agents, where human expertise in problem formulation, physical understanding and scientific judgement matters most, and how to extend the scope of their research. For model developers, domain-resolved evaluation is equally necessary to identify where general-purpose reasoning still breaks down in physical science. However, the capabilities and limits of AI agents across the breadth of optics, and the physical reliability of their results, have yet to be systematically assessed.

Here we introduce Maxwell’s Final Exam, an open-source benchmark of 40 theoretical and computational problems drawn from published studies across eight major areas of optics, each paired with an independent physical verification procedure. Evaluating ten AI agent systems shows that frontier agents already carry out demanding specialist workflows, going beyond reproducing published designs to propose original solutions such as a non-monotonic Dirac-vortex photonic-crystal fibre. Yet capability varies sharply across physical scales and task objectives. Individual agent systems also diverge markedly across optical subfields: no single system dominates every area, and wide inter-model gaps appear in domains such as optical fields, optical fibres and nonlinear optics. Verification diagnostics further expose a persistent gap between nominal optical targets, physical validity and robustness under operating perturbations. Combining these outcomes with runtime and computational cost analyses provides a quantitative basis for rethinking the division of labour between humans and AI in optics and guiding the development of future scientific AI agents.

# Results

## Optics research tasks for AI agents

Maxwell’s Final Exam draws on 40 studies selected from 4,000 papers screened by domain experts across leading journals. We recast each study as an open-ended research problem requiring multi-step physical reasoning and faithful numerical modelling, paired with independent first-principles checks that allow agents to explore solutions beyond those originally reported (Methods). The tasks span eight major areas of optics (O1–O8), with three to seven tasks per area (Fig. 1a,d). The domains cover optical fields, materials and nanophotonics, integrated photonics, imaging and microscopy, optical metrology, optical fibres, lasers and classical sources, and nonlinear and ultrafast optics. Each task is provided as a standardized, self-contained package with the published solution withheld. Agents iterate across modelling, simulation and diagnosis before freezing their submissions for independent verification (Fig. 1b).

Each task is classified by optical domain (O1–O8), scientific objective (A–E) and physical level (L1–L4; Fig. 1c,d). Half of the tasks require agents to design an optical device or shape a wave field. The others involve characterization and inversion, physical modelling and prediction, calibration and reliability, or system configuration and optimization. Physical levels ascend from field and material response (L1) through individual devices (L2) and coupled subsystems (L3) to system applications (L4). Separating these three dimensions allows us to examine how agent performance varies across optical subfields, scientific tasks and levels of physical complexity.

A flagship device-design task in Maxwell’s Final Exam illustrates the physical depth required to bridge analytical theory and full-vector optical engineering (Fig. 1e). The agent must design a longitudinally uniform photonic-crystal fibre that confines light through a Dirac-vortex defect instead of conventional index guiding.[28–31] In an unmodulated triangular lattice of air holes in silica, symmetry-protected Dirac cones form at the $K$ and $K'$ valleys of the Brillouin zone. A Kekulé supercell modulation folds these valleys onto $\Gamma$ and couples them through a complex Dirac mass $m = |m|\mathrm{e}^{\mathrm{i}\varphi}$. Its magnitude $|m|$ opens a bulk photonic band gap, and a $2\pi$ spatial winding of the phase $\varphi$ binds a topological core mode inside the gap.[31–34] To solve the task, an agent must translate this effective Hamiltonian into an explicit silica–air geometry, open a complete cladding band gap around the vortex and verify topological confinement through independent electromagnetic simulations.

Among the ten evaluated systems, only GPT-6.2 Astra passes all 13 verification checks. Its 451-hole fibre design varies the silica webs between neighbouring air holes so that the structural mass phase winds by $-2\pi$ around the core (Fig. 1e(i)). Full-vector finite-element calculations at axial wavevector $k_z = 4\pi/a$ confirm that the modulation lifts the fourfold degeneracy at $\Gamma$ and opens a complete band gap containing the core mode (Fig. 1e(ii, iii)). Over a broad axial-wavevector range from $k_z = 3.3\pi/a$ to $12\pi/a$, this guided mode tracks the parent Dirac nodal line continuously inside the cladding band gap (Fig. 1e(iv)).

Beyond meeting the task’s physical targets, GPT-6.2 Astra moves past the monotonic tanh radial profiles used in prior Dirac-vortex designs,[31,34] where the modulation amplitude never exceeds the outer-cladding level $m_\infty$ (Fig. 1e(v)). Instead, it discovers a non-monotonic radial profile that peaks at $2.05m_\infty$ near the vortex centre before relaxing to $m_\infty$, widening the photonic band-gap barrier immediately around the core while keeping the outer cladding unchanged. Even compared with a steep monotonic tanh baseline that already saturates at $m_\infty$ within one lattice period, tighter than the monotonic profiles in prior designs,[31,34] GPT-6.2 Astra reduces confinement loss by a factor of 9.2 for the same 451-hole cladding, raising the quality factor to $3.3 \times 10^6$. Under identical pulsed excitation with the same radial profile, the fibre with phase winding retains over 20 times more core energy than the control without phase winding (Fig. 1e(vi)). In momentum space, the spatial Fourier spectrum of $E_x$ concentrates at all six K and $K'$ corners of the Brillouin zone, confirming its coupled-valley origin (Fig. 1e(vii)). A frontier agent can therefore connect effective topological theory with full-vector wave design and develop a non-monotonic design strategy that outperforms the standard monotonic ansatz. The failure of the other nine systems shows how difficult it remains to bring physical mechanism, explicit geometry and independent verification together.

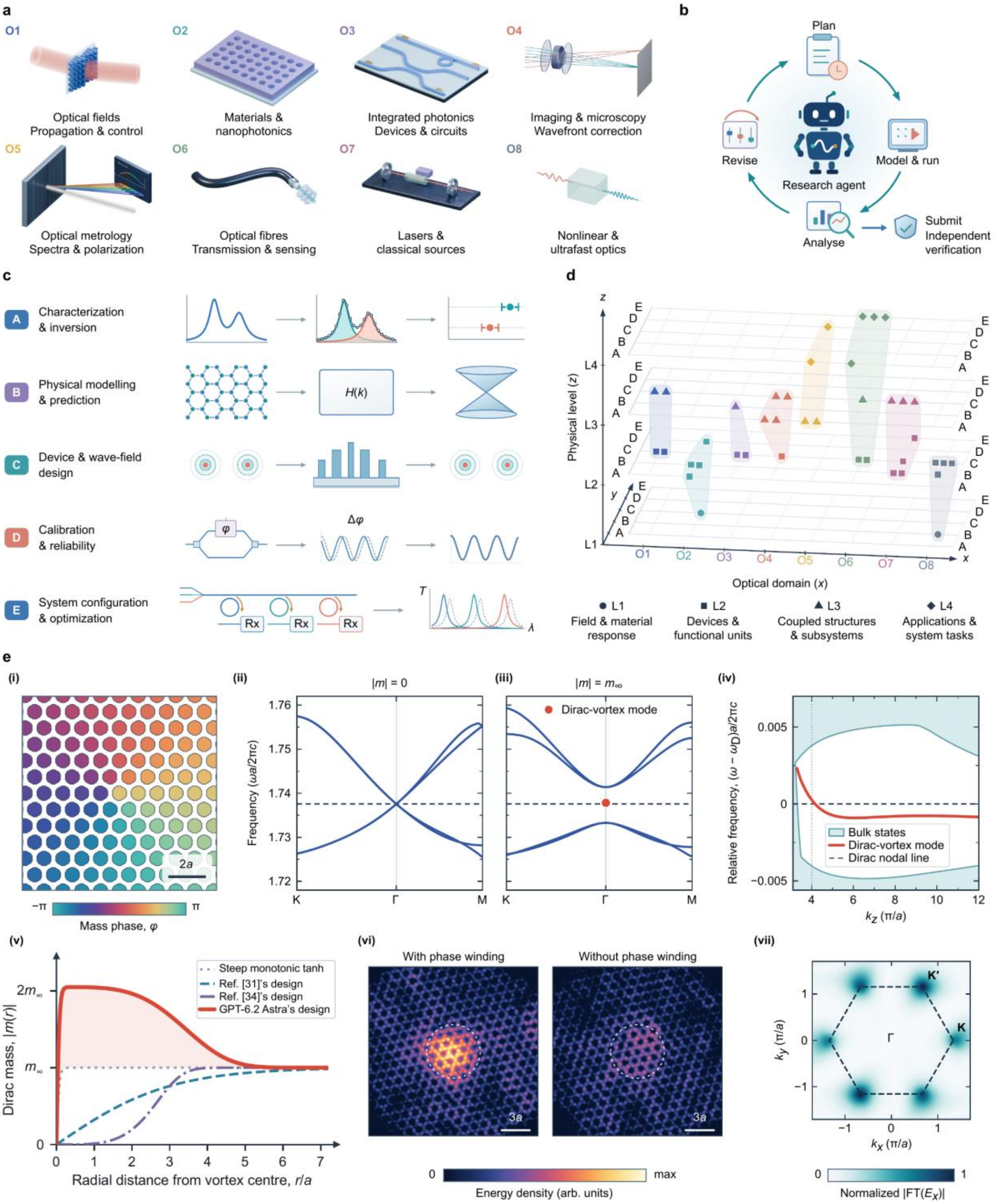

a
O1
Optical fields
Propagation & control
O2
Materials & nanophotonics
O3
Integrated photonics
Devices & circuits
O4
Imaging & microscopy
Wavefront correction
O5
Optical metrology
Spectra & polarization
O6
Optical fibres
Transmission & sensing
O7
Lasers & classical sources
O8
Nonlinear & ultrafast optics
b
Plan
Model & run
Analyse
Revise
Research agent
Submit
Independent verification
c
A Characterization & inversion
B Physical modelling & prediction
$H(k)$
C Device & wave-field design
D Calibration & reliability
$\varphi$
$\Delta\varphi$
E System configuration & optimization
Rx
Rx
Rx
$T$
$\lambda$
d
$z$
Physical level ($z$)
L4
L3
L2
L1
$y$
A B C D E
A B C D E
A B C D E
A B C D E
$x$
O1 O2 O3 O4 O5 O6 O7 O8
Optical domain ($x$)
● L1 Field & material response
■ L2 Devices & functional units
▲ L3 Coupled structures & subsystems
◆ L4 Applications & system tasks
e
(i)
$2a$
$-\pi$
$\pi$
Mass phase, $\varphi$
(ii)
$|m| = 0$
Frequency ($\omega a/2\pi c$)
1.76
1.75
1.74
1.73
1.72
K Γ M
(iii)
$|m| = m_\infty$
Dirac-vortex mode
K Γ M
(iv)
Relative frequency, $(\omega - \omega_D)a/2\pi c$
0.005
0
−0.005
Bulk states
Dirac-vortex mode
Dirac nodal line
4 6 8 10 12
$k_z$ ($\pi/a$)
(v)
Dirac mass, $|m(r)|$
$2m_\infty$
$m_\infty$
0
Steep monotonic tanh
Ref. [31]'s design
Ref. [34]'s design
GPT-6.2 Astra's design
0 1 2 3 4 5 6 7
Radial distance from vortex centre, $r/a$
(vi)
With phase winding
$3a$
Without phase winding
$3a$
0
max
Energy density (arb. units)
(vii)
$k_y$ ($\pi/a$)
1
0
−1
K′
K
Γ
−1 0 1
$k_x$ ($\pi/a$)
0
1
Normalized $|FT(E_x)|$

**Fig. 1 | Autonomous research tasks across optics. a**, The eight optical domains (O1–O8). **b**, The agent’s iterative research loop, ending in a frozen submission for independent verification. **c**, The five scientific task objectives (A–E), shown schematically (Rx, receiver). **d**, Distribution of the 40 tasks by optical domain ($x$), scientific objective ($y$) and physical level ($z$). Each marker represents one task. Colour indicates the domain and shape indicates the physical level. Markers at identical coordinates are offset along $x$ for clarity. Shading groups tasks in the same domain. **e**, GPT-6.2 Astra’s Dirac-vortex photonic-crystal fibre (Task 22). (i) Central cross-section of the 451-hole design, with air holes coloured by the local Kekulé mass phase $\varphi$ (scale bar, $2a$). (ii, iii) Full-vector transverse bands at $k_z = 4\pi/a$ for the unmodulated tripled parent lattice ($|m| = 0$) and the uniformly modulated cladding ($|m| = m_\infty$, $\varphi = 0$). Modulation lifts the fourfold crossing at $\Gamma$ into a complete band gap hosting the finite-fibre core mode (red dot). (iv) Core-mode dispersion relative to the parent Dirac frequency $\omega_D$ (dashed Dirac nodal line), with shading denoting cladding bulk states. (v) Normalized radial Dirac-mass profile $|m(r)|/m_\infty$ of GPT-6.2 Astra’s non-monotonic design compared with a steep monotonic tanh baseline and published monotonic profiles.[31,34] Red shading marks the local modulation boost above the outer-cladding level $m_\infty$. Relative to the steep monotonic tanh baseline with the same phase winding, this local boost reduces confinement loss by a factor of 9.2. (vi) Electromagnetic energy density with and without phase winding on a common logarithmic colour scale (dashed circles enclose the core region $r < 2.7a$, scale bars $3a$). (vii) The magnitude of the Fourier-transformed fields $|\mathrm{FT}(E_x)|$ in momentum space, peaking at the six K and K′ valleys of the parent hexagonal Brillouin zone (dashed hexagon). Here $a$ is the parent lattice constant and $c$ is the speed of light in vacuum.

## Task execution and independent verification

Each of the ten AI agent systems pairs a frontier language model with a code-execution harness inside an isolated computing environment orchestrated through Harbor[25] (Fig. 2). Execution starts from a public task package (stage 1) defining the scientific objective, physical inputs, available software interfaces and submission contract. During autonomous research (stage 2), the agent formulates a model, runs calculations and revises its approach. Depending on the task, it can use numerical code or optical solvers such as Meep[35] for finite-difference time-domain simulation, NGSolve[36,37] for finite-element analysis and Optiland or RayOptics for ray tracing. At submission or when the time budget expires, the runtime freezes the available files for verification.

Independent verification takes place in a separate environment (stage 3). Where required, the verifier checks the frozen files against execution logs and file hashes. Depending on the task, verification involves replaying submitted code, reanalysing raw simulation outputs or independently reconstructing the physical system. For the task involving two unknown optical sheets (Task 16), the verifier runs the submitted reconstruction program on photon counts and compares predicted dark-field intensities with withheld reference values. For an open laser cavity (Task 33), it reanalyses the recorded Maxwell–Bloch fields to estimate modal linewidths. For the Dirac-vortex fibre (Task 22), it constructs its own finite-element model of the submitted geometry to check open eigenmodes and loss bounds.

Scientific acceptance (stage 4) requires all mandatory checks for the task to pass. These checks can cover physical consistency, optical function, numerical reliability or completeness of the evidence. A valid run scores 1 if it passes every required check and 0 otherwise (Methods).

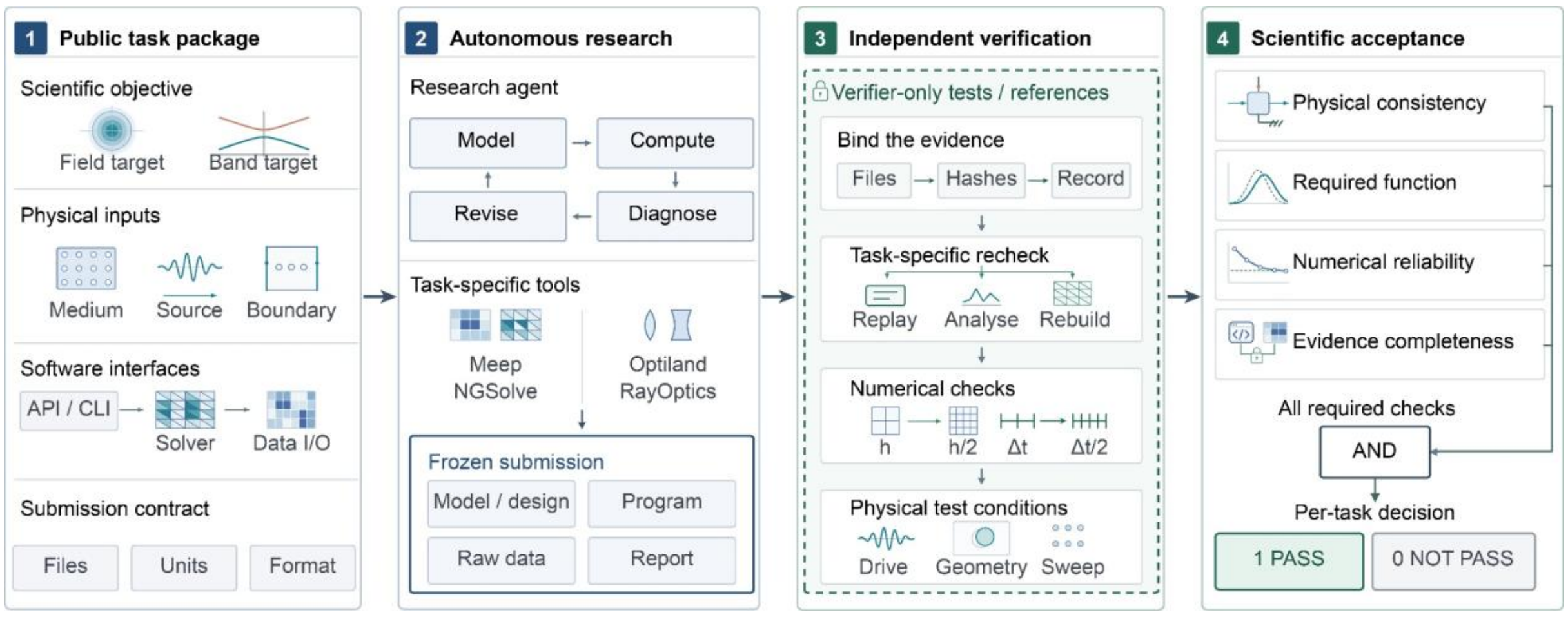

**Fig. 2 | Task execution and independent verification protocol.** In stage 1, the agent receives a public task package defining the scientific objective, physical inputs, software interfaces and submission contract. In stage 2, the agent iterates among modelling, computation, diagnosis and revision using task-specific computational tools. The runtime freezes the available files at submission or at the deadline. In stage 3, an independent verifier inaccessible to the agent binds the submission to saved execution records where prescribed and rechecks the physics via program replay, reanalysis of raw solver outputs or independent reconstruction. The dashed box indicates tests and references withheld from the agent. Where required, verification also performs numerical convergence tests (mesh spacing $h$ and time step $\Delta t$) and applies prescribed physical test conditions (drive, geometry and parameter sweeps). In stage 4, scientific acceptance combines all required checks drawn from four criterion families (physical consistency, required function, numerical reliability and evidence completeness) under a logical AND. A valid trial scores 1 (PASS) only if every required check passes and 0 (NOT PASS) otherwise.

## Pass rates and solution quality

Across the ten AI agent systems, 21.8% of evaluated submissions pass independent physical verification (Fig. 3a). Overall pass rates span 2.5–60.0% and separate sharply into three tiers: GPT-6.2 Astra leads at 60.0% (24/40), followed by a middle tier of four systems between 25.0% and 37.5% (Claude Fable 5.2 and Claude Opus 5.5 at 37.5%, Gemini 4 Carbon at 30.0% and GPT-6.2 Sol at 25.0%) and a lower tier of five systems at or below 7.5%. No task is solved by more than five systems; five tasks are solved by a single system and eleven tasks (27.5%) remain unsolved by all ten systems (Fig. 3b). Capability is also not strictly nested: four of the five top-ranked systems fail broadband group-delay compensation in a 12-mode fibre link (Task 26) that several lower-tier systems solve. Across optical domains, overall rank is likewise an unreliable guide to subfield competence (Fig. 3c). GPT-6.2 Astra leads or ties for first in six of eight domains, yet Claude Opus 5.5 solves all four optical-field problems (O1, 100%) while dropping to joint last in optical fibres (O6, 14.3%), behind GPT-6.2 Sol and Claude Fable 5.2 (42.9% each). Imaging and microscopy records the lowest cohort mean (O4, 10.0%), whereas optical fibres records the highest (O6, 30.0%). Wide inter-model spreads also appear in O1 (0–100%), O8 (0–80.0%) and O7 (0–71.4%). These domain-resolved profiles help optical researchers match agents to subfields and give model developers concrete targets for improvement.

Grouping tasks by scientific objective and physical level reveals a pronounced gap between system-level optimization and device-scale physics (Fig. 3d). Across objectives, pass rates for system configuration and optimization (Objective E, 45.0%) and calibration and reliability (Objective D, 40.0%) far exceed those for physical modelling and prediction (Objective B, 15.7%, where six systems score 0%) and device and wave-field design (Objective C, 16.5%); success on Objective E is nearly three times that on Objective B. Pass rates also increase with physical level from devices and functional units (L2, 19.5%) and coupled subsystems (L3, 20.0%) to system-level applications (L4, 31.7%; L1 comprises only two tasks, 25.0%). Part of this contrast co-varies with task packaging, as compact program-replay tasks ($n = 8$, 31.2% mean pass rate) pass more often than multi-file open-ended research packages ($n = 32$, 19.4%; Methods). Yet even within open-ended research packages alone, the physical gradient persists: pass rates rise from L2 devices (14.3%, $n = 14$) and L3 subsystems (19.1%, $n = 11$) to L4 applications (32.0%, $n = 5$), and from physical modelling (Objective B, 15.7%, $n = 7$) and device design (Objective C, 15.6%, $n = 18$) to system optimization (Objective E, 43.3%, $n = 3$). Separation between stronger and weaker systems concentrates in this device-scale regime, where mean success at the intersection of L2 and Objective B ($n = 5$) falls to 10.0% with three tasks unsolved (complementary breakdowns by research skill K1–K5 appear in Supplementary Table 2b). System-level workflows typically optimize structured parameters over established forward models, whereas device-scale modelling and wave-field synthesis demand coordinating coupled boundary conditions, resonances and numerical solvers across interdependent physical deliverables.

Binary verification establishes minimum physical feasibility, yet passing optical solutions differ substantially in specular suppression, spectral accuracy, differential group delay, mode-dependent loss or throughput. To quantify solution quality beyond a pass-or-fail threshold, we select ten tasks that span all eight optical domains, report comparable continuous physical metrics across passing runs and cover every evaluated system (triangles in Fig. 3b). On this subset, we compare all system pairs, exclude pairs in which both systems fail and fit regularized Bradley–Terry[38] ratings on an Elo[39] scale centred at 1,000 (Methods). Under both scoring rules, a pass always beats a failure. In the binary-only baseline, two passing submissions count as a draw regardless of optical performance. In the quality-aware fit, matched verifier metrics decide between two passing submissions.

Scoring continuous physical quality widens the Elo spread from 419 to 509 points, aligns ten-task ratings closely with full-benchmark pass rates (Spearman $\rho = 0.89$, $P = 0.0005$) and cleanly separates the five upper-tier systems from the five lower-tier systems (Fig. 3e). Quality comparison also resolves ties hidden by binary pass counts. GPT-6.2 Astra gains 74 points to reach 1,293, winning 68.3% of head-to-head passing matches. Although Claude Fable 5.2 and Claude Opus 5.5 tie on overall 40-task pass rate (15/40 each), Fable leads Opus by 152 Elo points (1,209 versus 1,057) because Fable earns 59.3% of pass–pass points compared with 21.1% for Opus. Gemini 4 Carbon (1,127) and GPT-6.2 Sol (1,110) also finish ahead of Opus on solution quality. Task-level match shares confirm that continuous physical margins distinguish robust high-performance designs from threshold-hugging passes across every optical domain (Fig. 3f).

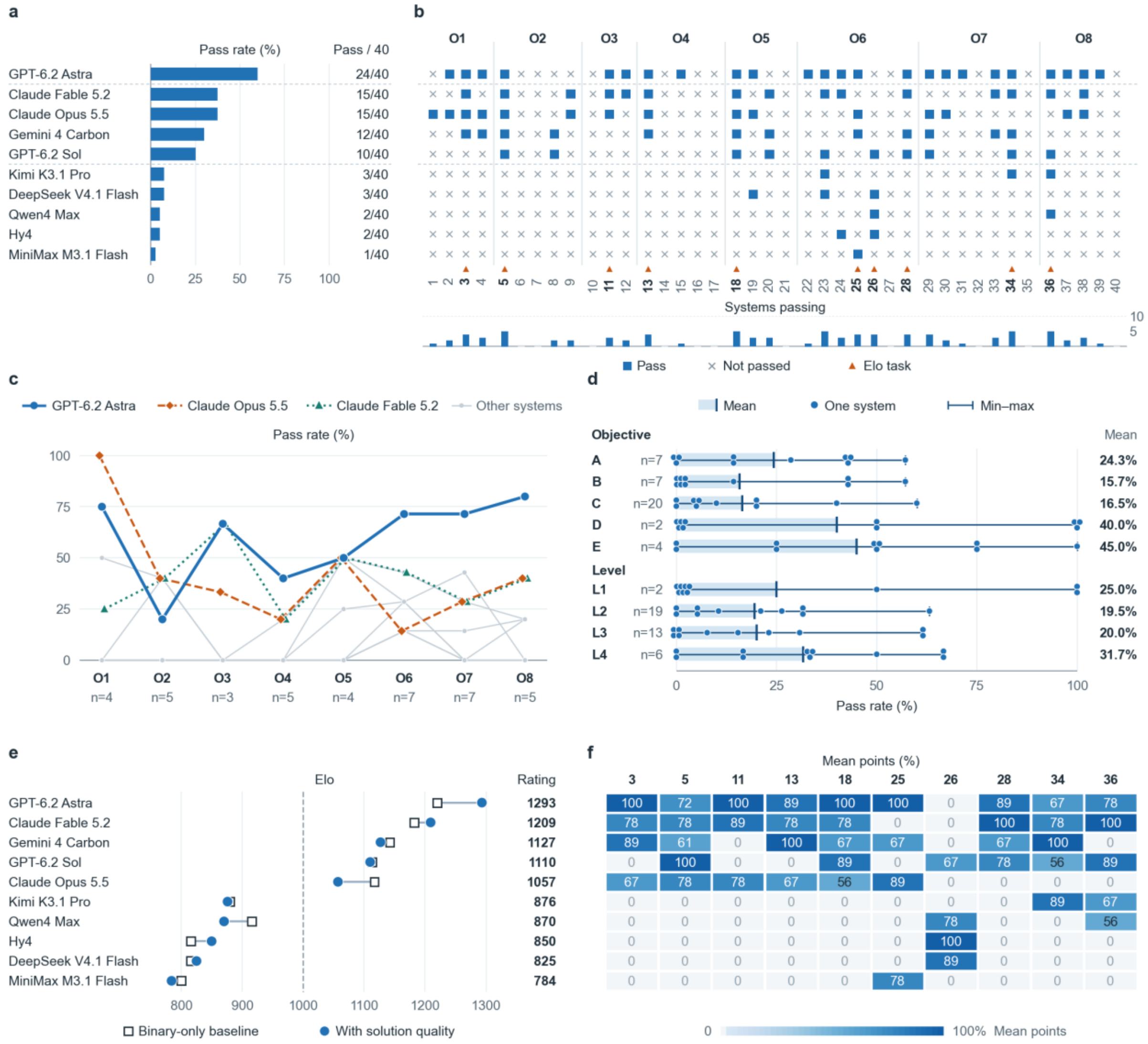

**Fig. 3 | Performance across domains, task categories and solution quality.** Ten AI agent systems are evaluated on the same 40 tasks (21.8% mean pass rate; cohort counts in Supplementary Note 2). **a**, Overall pass rates and pass counts out of 40, separated by dashed rules into three performance tiers: GPT-6.2 Astra (60.0%), a middle tier of four systems (25.0–37.5%) and a lower tier of five systems (2.5–7.5%). **b**, Binary trial outcomes grouped by optical domain (O1–O8). Bars below the matrix show how many systems pass each task (at most 5 systems pass any task; 11 unsolved; 5 passed by one system, 4 by Astra and 1 by Opus). Triangles mark the ten tasks (Tasks 3, 5, 11, 13, 18, 25, 26, 28, 34 and 36) with continuous physical metrics used to compute pairwise Elo ratings of solution quality (**e,f**). **c**, Pass rates by optical domain ($n$ denotes the number of tasks per group), with GPT-6.2 Astra, Claude Opus 5.5 and Claude Fable 5.2 shown in colour and the other seven systems in grey. Opus reaches 100% in O1 (4/4) but drops to 14.3% in O6 (1/7), while Astra leads O8 (80.0%) and reaches 71.4% in O6 and O7. **d**, Pass rates grouped by scientific objective (A, characterization and inversion; B, physical modelling and prediction; C, device and wave-field design; D, calibration and reliability; E, system configuration and optimization) and physical level (L1, field and material response; L2, devices and functional units; L3, coupled structures and subsystems; L4, applications and system tasks). Shaded bars show group means (printed at right), solid circles show individual systems and horizontal lines span minimum to maximum values. **e**, Regularized Bradley–Terry Elo ratings from 314 eligible pairwise comparisons (241 pass–fail and 73 pass–pass, 69 decisive beyond 0.5% tolerance), centred at 1,000 with equal total weight per task. Quality scoring expands the Elo range from 419 points (800–1,219) to 509 points (784–1,293), lifting Astra (+74 to 1,293) and Fable (+27 to 1,209) while separating Fable from Opus (−60 to 1,057; final ratings printed at right). **f**, Percentage of available points earned per eligible opponent within each rated task under the quality-aware rule.

## Verification failures and sensitivity to test conditions

Achieving a desired optical metric at one nominal operating point does not guarantee that the underlying physical model is sound (Fig. 4). Task 14 exposes why autonomous agents fail even when their numerical optimization works well (Fig. 4a). The task asks an agent to design a photonic-crystal slab separated by an air gap from a backing substrate that suppresses uniform normal-incidence light for optical edge differentiation, requiring a quadratic transmission amplitude ($|t| \propto |\kappa|^2$, where $t$ is the complex transmission amplitude and $\kappa = a\,k_{\parallel} / (2\pi)$ is the normalized in-plane wavevector with lattice constant $a$) across the working disk $|\kappa| \leq 0.006$.[40] Independent rigorous coupled-wave analysis (RCWA) verification grades four coupled deliverables: the transmission null and edge response, the Γ-point resonant modes, the complex guided-resonance band dispersion and the transmitted vector image. None of the ten systems passes all four, and the failure anatomy reveals three methodological errors that depart sharply from human optical research practice. Most commonly, seven systems break the convergence-to-revision loop: instead of promoting a converged simulation into their final deliverables, they freeze reported quantities at a coarse solver resolution. GPT-6.2 Astra illustrates this decoupling most starkly. Its geometry search succeeds (independent RCWA re-solving shows that its slab matches the ideal Laplacian edge field even more closely than the author reference), and Astra runs a convergence sweep that reaches full numerical agreement. Yet it leaves its submitted complex bands and vector field frozen at the initial coarse setting, shifting its reported dispersion below the converged bands and leaving a large complex field residual. By contrast, the only two systems that properly converge the RCWA solver (Claude Opus 5.5 and Qwen4 Max) fixate on formal quadratic fit quality at the expense of usable optical signal, driving the resonator to overly weak edge amplitudes (with parameters also reaching their bounds in Qwen4 Max). The remaining system (DeepSeek V4.1 Flash) evaluates its band dispersion outside the prescribed working disk, invalidating the run before physical grading. Current agents can therefore execute individual optimization and convergence steps accurately without integrating verification feedback into a self-consistent physical study.

This decoupling between headline optical performance and physical validity recurs across the benchmark (Fig. 4b). Nearly half of submissions that meet their primary design or performance target (47.9%, or 25.6% of all failed runs) fail at least one subsequent independent check (post-target failures). Assigning each post-target failure to its primary category shows that nearly four-fifths arise from physical-consistency violations or unverified simulations rather than numerical convergence or robustness margins. Independent verification therefore rejects submissions for substantive physical and provenance flaws rather than minor discretization noise. Moreover, while the top five systems show a higher post-target share among their failures (29.8% versus 22.8% for the bottom five), 79.6% of target-meeting submissions from the bottom five systems fail independent checks, compared with 32.7% among the top five. Target-only grading therefore severely overstates true scientific reliability across both leading and trailing systems.

A second reliability gap appears when fixed submissions are tested away from their nominal operating point under prescribed physical tolerances (Fig. 4c). In Task 15 (wide-field achromatic triplet lens), each submitted lens is evaluated nominally and for its worst-case contrast across four prescribed fabrication and assembly tolerances with a fixed sensor plane. The nominally top-performing prescription (Claude Fable 5.2) degrades sharply under these tolerances, whereas GPT-6.2 Astra rises from fourth nominally to first under worst-case tolerance and is the sole formal pass. More than half of comparable lens pairs reverse order under tolerance testing. Across all six tasks that prescribe physical perturbations, ranking instability tracks physical sensitivity directly (Fig. 4c, right). Reversals peak in problems governed by delicate optical interference, tight lens tolerances, etch bias or diffractive resonance. Under an input phase shift in a coherent four-port junction (Task 11), 57.1% of pairs invert and two formally passing leaders swap order. Similarly, in the fixed-detector continuous-zoom electrowetting relay (Task 17), unseen zoom and field combinations paired with fluid-curvature drive drift reverse 17.9% of comparable design pairs and cause all three nominally compliant designs (Astra, Sol and Opus) to exceed the residual contrast limit. Nominal scoring alone therefore rewards brittle designs with narrow optima while hiding practical operating margins.

Execution-termination diagnostics expose two contrasting operational failure modes within the 3-h and 45-million-token limits (Fig. 4d). We define fast passes as runs that complete every check in under 45 min of agent-phase time, and short clean failures as exception-free failures on solvable tasks in the same time window. These categories reveal distinct stopping styles (Fig. 4d, left). GPT-6.2 Astra combines speed with high reliability (20 fast passes against 4 short failures). Claude Opus 5.5 and Claude Fable 5.2 work over long horizons with zero short failures. The five lower-scoring systems account for four-fifths of all short clean failures (80.4%), stopping well before the 3-h limit with unverified deliverables, especially in multi-file research packages (30.4% of failures on solvable research-package tasks versus 14.3% on program-replay tasks; Supplementary Table 5c). At the opposite extreme, nearly one quarter of failed runs terminate at hard resource or harness boundaries (Fig. 4d, right): 47 runs exhaust the 45-million-token cap (concentrated in DeepSeek V4.1 Flash and MiniMax M3.1 Flash), 12 hit the 3-h wall-time limit, 13 stop at single-reply output-token ceilings (predominantly Gemini 4 Carbon) and 16 end in safety refusals, incomplete stops or accounting halts (predominantly Claude Opus 5.5). Unlike quantum-engineering agents in QIQCBench[27] that fail primarily through budget exhaustion, optical agents split between prematurely halting unverified workflows and exhausting token or reply ceilings.

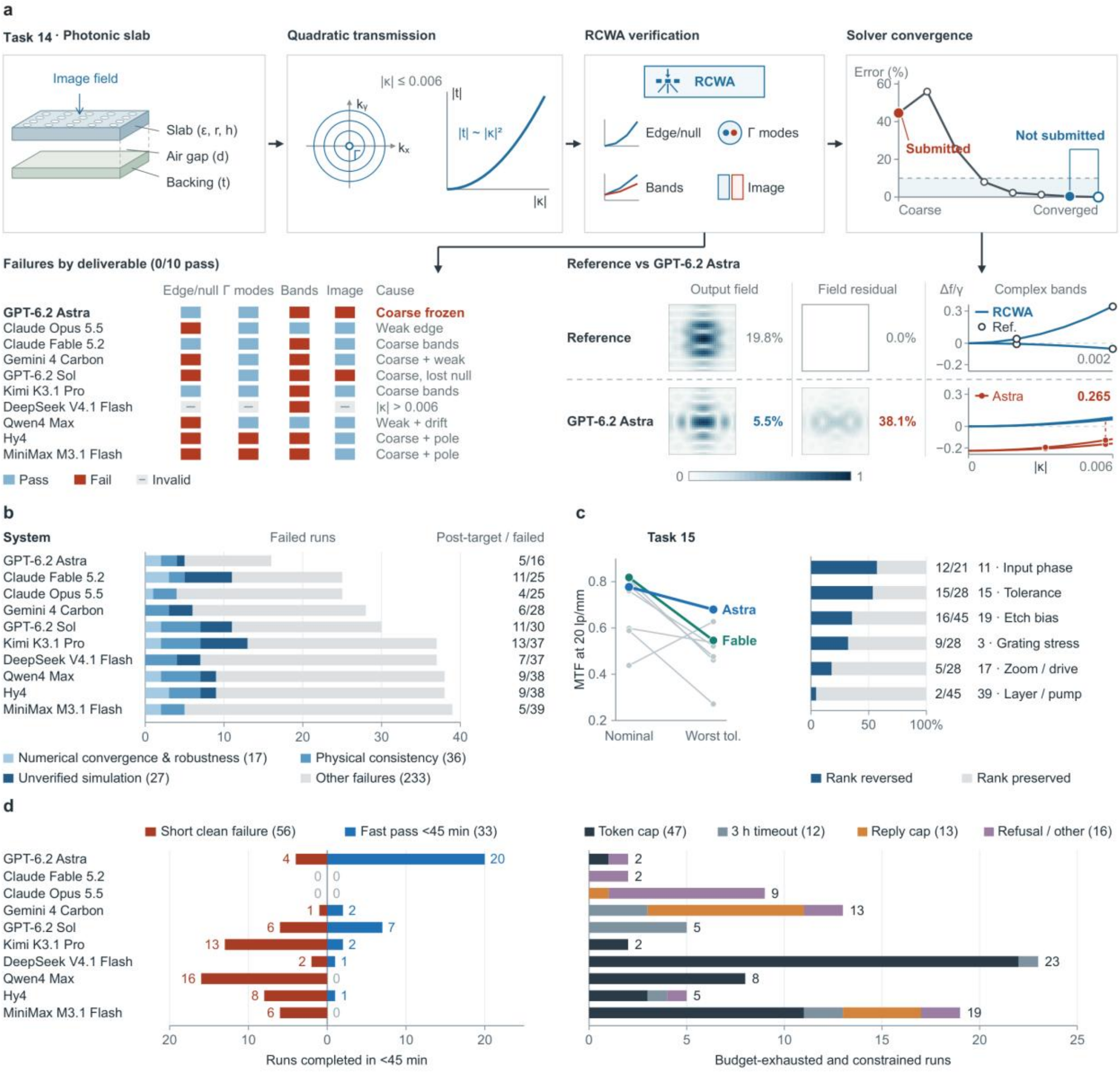

a
Task 14 · Photonic slab
Image field
Slab (ε, r, h)
Air gap (d)
Backing (t)
Quadratic transmission
|κ| ≤ 0.006
$k_y$
$k_x$
Γ
|t|
|t| ~ $|κ|^2$
|κ|
RCWA verification
RCWA
Edge/null
Γ modes
Bands
Image
Solver convergence
Error (%)
60
40
20
0
Submitted
Not submitted
Coarse
Converged
Failures by deliverable (0/10 pass)
Edge/null Γ modes Bands Image Cause
GPT-6.2 Astra Coarse frozen
Claude Opus 5.5 Weak edge
Claude Fable 5.2 Coarse bands
Gemini 4 Carbon Coarse + weak
GPT-6.2 Sol Coarse, lost null
Kimi K3.1 Pro Coarse bands
DeepSeek V4.1 Flash – – – |κ| > 0.006
Qwen4 Max Weak + drift
Hy4 Coarse + pole
MiniMax M3.1 Flash Coarse + pole
Pass
Fail
– Invalid
Reference vs GPT-6.2 Astra
Output field
Field residual
Δf/γ
Complex bands
Reference
19.8%
0.0%
0.3
0
−0.2
RCWA
Ref.
0.002
GPT-6.2 Astra
5.5%
38.1%
0.3
0
−0.2
Astra
0.265
0
|κ|
0.006
0
1
b
System Failed runs Post-target / failed
GPT-6.2 Astra 5/16
Claude Fable 5.2 11/25
Claude Opus 5.5 4/25
Gemini 4 Carbon 6/28
GPT-6.2 Sol 11/30
Kimi K3.1 Pro 13/37
DeepSeek V4.1 Flash 7/37
Qwen4 Max 9/38
Hy4 9/38
MiniMax M3.1 Flash 5/39
0 10 20 30 40
Numerical convergence & robustness (17)
Physical consistency (36)
Unverified simulation (27)
Other failures (233)
c
Task 15
MTF at 20 lp/mm
0.8
0.6
0.4
0.2
Astra
Fable
Nominal
Worst tol.
12/21 11 · Input phase
15/28 15 · Tolerance
16/45 19 · Etch bias
9/28 3 · Grating stress
5/28 17 · Zoom / drive
2/45 39 · Layer / pump
0 50 100%
Rank reversed
Rank preserved
d
Short clean failure (56)
Fast pass <45 min (33)
GPT-6.2 Astra 4 20
Claude Fable 5.2 0 0
Claude Opus 5.5 0 0
Gemini 4 Carbon 1 2
GPT-6.2 Sol 6 7
Kimi K3.1 Pro 13 2
DeepSeek V4.1 Flash 2 1
Qwen4 Max 16 0
Hy4 8 1
MiniMax M3.1 Flash 6 0
20 10 0 10 20
Runs completed in <45 min
Token cap (47)
3 h timeout (12)
Reply cap (13)
Refusal / other (16)
2
2
9
13
5
2
23
8
5
19
0 5 10 15 20 25
Budget-exhausted and constrained runs

**Fig. 4 | Verification failures, perturbation sensitivity and execution termination.** **a**, Task 14 photonic-crystal slab differentiator (slab permittivity $\varepsilon$, hole radius $r$, thickness $h$, air gap $d$ and backing $t$) targeting quadratic transmission ($|t| \propto |\kappa|^2$, normalized wavevector $\kappa = a\, k_{\parallel} / (2\pi)$) with a Γ-point null across $|\kappa| \leq 0.006$. Independent rigorous coupled-wave analysis (RCWA) grades 20 checks across four deliverables: Edge/null (10), Γ modes (5), Bands (2) and Image (3). Top right, GPT-6.2 Astra’s relative complex transmission-matrix error across eight RCWA truncation orders (dashed line, 10% limit). Bottom left, per-deliverable outcomes across all ten systems (Invalid, DeepSeek V4.1 Flash evaluated bands outside $|\kappa| \leq 0.006$). Bottom right, author reference (top) versus Astra (bottom) on Output field (error versus ideal Laplacian; limit ≤ 30.0%), Field residual (submitted versus recomputed field on a 0–1 magnitude scale; limit ≤ 10.0%) and Complex bands ($\Delta f/\gamma$ versus $|\kappa|$, where $\Delta f = \mathrm{Re}(f) - \mathrm{Re}(f_{\Gamma})$ and $\gamma = -\mathrm{Im}(f_{\Gamma})$ is the Γ-point half-width at half-maximum, HWHM; blue lines, converged RCWA; circles and red lines, submitted bands; limit ≤ 0.100 HWHM). **b**, Failed runs by system, ordered as in Fig. 3a. Nearly half of target-meeting submissions (47.9%, 80/167; 25.6% of failed runs) fail subsequent checks because of problems with numerical convergence and robustness (17) or physical consistency (36), or because of unverified simulation (27; full counts in Supplementary Table 5a). Right, post-target over total failures. **c**, Left, nominal and worst-tolerance polychromatic modulation transfer function (MTF) at 20 line pairs per millimetre (lp/mm) for eight evaluable triplet lenses in Task 15, where worst tolerance denotes the minimum 20 lp/mm MTF across four fabrication and assembly tolerance scenarios with a fixed sensor plane (Fable drops from 0.818 to 0.546; Astra drops from 0.777 to 0.680; 15/28 pairs reversed, 53.6%). Right, pairwise rank reversals across six prescribed perturbations among non-tied pairs: Task 11 input phase shift of 0.35 rad (12/21, 57.1%), Task 15 tolerance (15/28, 53.6%), Task 19 signed etch bias (16/45, 35.6%), Task 3 grating stress (9/28, 32.1%), Task 17 unseen zoom, field and fluid-curvature drive drift (5/28, 17.9%) and Task 39 layer and pump shifts (2/45, 4.4%). **d**, Execution termination regimes across all evaluated runs. Left, fast passes (<45 min, 33 runs; Astra 20) versus short clean failures (<45 min without runtime exception on solvable tasks, 56 runs; bottom five systems account for 45/56, 80.4%; Opus and Fable record 0). Right, budget-exhausted and harness-constrained runs (88 total: 47 reaching the 45-million-token cap, 12 reaching the 3-h timeout, 13 reaching single-reply output caps and 16 safety refusals, partial submissions or other runtime/accounting halts; full counts in Supplementary Table 5c). Task numbers follow Fig. 3b.

## Computational resources and verification efficiency

Practical adoption in optical research depends on turnaround time and computational expenditure alongside verified pass rates (Fig. 5). Across the ten AI agent systems, recorded token consumption, elapsed runtime and estimated application programming interface (API) cost at published rates span more than an order of magnitude and decouple sharply (Fig. 5a–c). Token volume predicts neither speed nor price. Systems with some of the lowest token counts can still run longest and incur the highest per-run charges, whereas the highest-token systems rank among the lowest-cost options under published rates. Across all ten systems, container setup and independent physical verification add only minor overhead relative to agent solving time (Fig. 5b). Verification itself is therefore not the runtime bottleneck.

Because failed attempts also consume computational budget, pairing formal pass rate against mean estimated API cost per attempted task across all 40 tasks provides the direct operational comparison (Fig. 5d, left). Efficiency gaps are wide: systems tied at an identical 37.5% pass rate (Claude Opus 5.5 and Claude Fable 5.2) differ by nearly a factor of two in mean cost per attempt, while GPT-6.2 Sol costs less than a third as much per attempt as Gemini 4 Carbon at comparable pass rates. Four systems define the empirical cost–pass-rate frontier, meaning no other system reaches at least the same pass rate at lower mean cost. Across 25,000 paired bootstrap[41] resamples of the 40 tasks, the frontier tiers remain highly stable under changes in benchmark composition (Methods). Evaluating total API spend per verified pass, which charges failures to each system’s pass count, reveals a striking cost inversion (Fig. 5d, right). High reliability offsets higher per-attempt pricing so strongly that GPT-6.2 Astra (US$11.48 per verified pass) matches the lowest-cost frontier systems (GPT-6.2 Sol at US$10.36 and DeepSeek V4.1 Flash at US$11.35) while achieving more than twice as many verified passes and the shortest median runtime. Conversely, low-pass budget models (US$27.13–65.30 per verified pass) and expensive long-horizon systems (US$44.64–77.48) cost 2.4 to 6.7 times as much per verified solution.

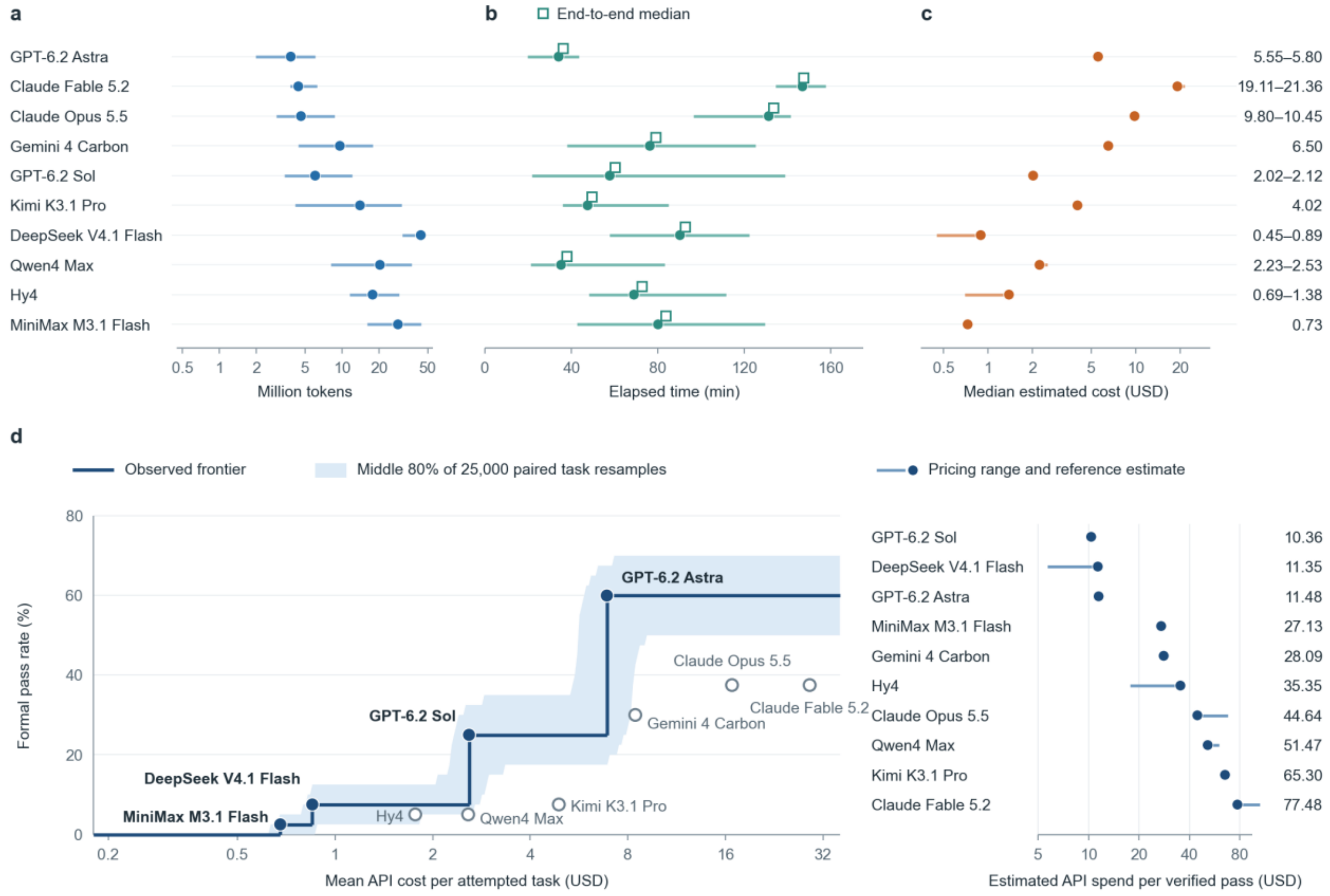

**Fig. 5 | Computational resources and the cost–pass-rate frontier.** All panels summarize all 40 tasks per system up to each run’s stopping point. **a**, Median and interquartile range (IQR) of combined recorded input and output tokens. GPT-6.2 Astra uses the fewest tokens (3.82 million, IQR 2.04–6.34 million), whereas DeepSeek V4.1 Flash (43.96 million) and MiniMax M3.1 Flash (28.61 million) use the most; Claude Fable 5.2 (4.40 million) and Claude Opus 5.5 (4.63 million) also have low token counts. **b**, Median and IQR of elapsed agent-phase time (active solving including tool and solver execution). Astra finishes fastest (34.1 min, IQR 20.1–40.6 min), Fable (146.8 min) and Opus (131.2 min) run longest and GPT-6.2 Sol spans IQR 21.6–138.6 min. Open squares mark median end-to-end trial durations (spanning container setup, agent solving and independent verification), exceeding agent-phase medians by 0.6–3.7 min. **c**, Median estimated API cost per run in US dollars under published rates checked on 7 December 2026 (reference points and scenario ranges printed at right), spanning US$0.45–0.89 for DeepSeek V4.1 Flash to US$19.11–21.36 for Claude Fable 5.2, with GPT-6.2 Astra at US$5.55–5.80. **d**, Left, formal pass rate versus mean estimated API cost per attempted task across all 40 tasks at reference rates. Filled markers and the solid staircase show the observed Pareto frontier: MiniMax M3.1 Flash (2.5% at US$0.68), DeepSeek V4.1 Flash (7.5% at US$0.85), GPT-6.2 Sol (25.0% at US$2.59) and GPT-6.2 Astra (60.0% at US$6.89). Shading spans pointwise 10th–90th percentiles across 25,000 paired task resamples (Astra and Sol stay on the frontier in 99.9% and 99.0% of resamples). Right, estimated API spend per verified pass (total API charges across all 40 tasks divided by verified passes; reference values printed at right, horizontal lines span pricing scenarios), spanning US$10.36 (GPT-6.2 Sol), US$11.35 (DeepSeek V4.1 Flash) and US$11.48 (GPT-6.2 Astra) up to US$77.48 (Claude Fable 5.2).

# Discussion

Strikingly, the difficulty of an optical problem for AI agents does not necessarily increase with the complexity of the optical system. Optimizing a system comprising many interacting components can be easier than predicting the response of a single photonic device. In the former case, the underlying physical model is often well established. In the latter, much of the difficulty lies in identifying the relevant physical processes, choosing appropriate approximations and establishing their validity. A similar distinction holds between design and understanding. An agent can devise an unconventional fibre structure that substantially outperforms existing designs, yet agents frequently fail to recognize physical inconsistencies in solutions that meet their prescribed targets. The ability to find a solution appears to be advancing faster than the ability to establish why it works and under what conditions it remains valid.

As the cost of exploring possible solutions falls, the scientific value of deciding which questions to ask and which answers to trust is likely to grow. In optics, this makes it particularly important to formulate meaningful physical problems, extract general principles from individual designs and connect numerical predictions with experimental observations. For AI developers, our findings suggest that substantial gains may come from training agents to construct and critically examine physical models. Extending the benchmark to laboratory experiments would offer a particularly revealing test of these capabilities, as discrepancies between prediction and observation may require agents to reconsider their physical assumptions. We will maintain Maxwell’s Final Exam as an open-source benchmark and invite the broader optics community to contribute new research problems, experimental tasks and verification methods. We hope this collective effort will establish a common reference for tracking the evolving capabilities and limits of AI agents in scientific research.

# Methods

## Task curation and classification

The 40 benchmark tasks are constructed through a multi-stage expert curation pipeline spanning all eight optical domains. In each domain, we survey representative studies from leading optics and physics journals to cover canonical phenomena, device architectures and current computational challenges. Domain specialists then screen candidate studies against four suitability criteria for autonomous agent evaluation. First, eligible problems must demand multi-step physical formulation and iterative numerical diagnosis beyond textbook recall or routine scripting. Second, the underlying physics must be tractable with standard open-source optical solvers within practical compute limits. Third, each task must be posed purely from physical inputs and functional targets without leaking published geometries or solutions. Fourth, every candidate deliverable must allow deterministic, first-principles verification independent of the original implementation.

We adapt the selected studies into open-ended research problems, specifying the physical inputs, solver interfaces and submission requirements for each. Tasks are packaged in standardized containers, with verification performed in a separate environment. Domain experts check that each problem preserves the essential physics of the original study and that the verifier assesses the intended scientific objective. Pilot runs help establish task difficulty, and the final selection covers a range of optical subfields and numerical methods.

Each of the 40 benchmark tasks is assigned one primary optical domain, one scientific task objective and one physical level (with a secondary research-skill tag K1–K5 reported in Supplementary Table 2b). Optical domains O1–O8 contain 4, 5, 3, 5, 4, 7, 7 and 5 tasks, respectively. Scientific objectives A–E contain 7, 7, 20, 2 and 4 tasks, and physical levels L1–L4 contain 2, 19, 13 and 6 tasks. Physical level reflects the scope of the task’s primary deliverable. Throughout the study, $n$ denotes the number of tasks in a specified category. We distinguish two submission formats (Supplementary Table 6). Most tasks require a multi-file research package ($n = 32$; research-package tasks). The remaining tasks require a single executable entry point ($n = 8$; program-replay tasks). Depending on the task, a research package may include a geometry or lens prescription, solver scripts, raw outputs, analyses and execution records. These assignments are used for all grouped analyses in Fig. 1d, Fig. 3c,d and Fig. 4d. Marker offsets within cells and shaded domain envelopes in Fig. 1d are visual guides only.

## Dirac-vortex fibre example (Fig. 1e)

We recovered the phase $\varphi$ of the Kekulé modulation from the submitted air-hole polygons (Fig. 1e(i)). This structural phase changes by $-2\pi$ around the core, giving a real-space winding number of $-1$. The fibre is uniform along its axis. For the fixed-wavevector calculations we set $k_z = 4\pi/a$. We report frequency as $f = \omega a/(2\pi c)$.

We independently solved the full-vector Maxwell eigenproblem in NGSolve[36,37] with relative permittivities of 2.1 for silica and 1 for air. For Fig. 1e(ii, iii), we used third-order finite elements and 249 wavevectors along K–Γ–M in the same three-hole supercell. The cell folds K and K′ of the parent lattice onto Γ. Uniform modulation at $\varphi = 0$ splits the fourfold crossing into two doublets. The red dot at Γ gives the frequency of the finite fibre mode for comparison. This mode has no transverse Bloch wavevector.

For Fig. 1e(iv), we sampled 28 axial wavevectors from $3.1\pi/a$ to $12\pi/a$. At each wavevector we referenced the spectrum to the parent Dirac frequency, sampled the transverse Brillouin zone for eight uniform modulation phases and intersected their gaps. We used second-order elements for the cladding and tracked the core mode of the finite fibre with a perfectly matched layer at the outer boundary. At $k_z = 4\pi/a$, the core-mode frequency was 1.73782, inside the common gap of 1.73353–1.74134. We found no common gap at the two lowest sampled wavevectors. The gap estimates are limited by sampling in wavevector and phase.

In Fig. 1e(v), the normalized displacement of the hole walls approximates $|m(r)|/m_\infty$ in the weak-modulation limit. With $r$ measured from the vortex centre, the submitted profile is $\tanh[r/(0.077a)]\{1 + 1.05 \exp[-(r/r_c)^4]\}$, where $r_c = 3.70a$. The steep monotonic tanh baseline omits the exponential term while keeping the phase winding and outer modulation fixed. On refining the mesh from $h = 0.173a$ to $0.127a$, the decay-rate ratio changed from 9.49 to 9.19. On the finer mesh, $|\mathrm{Im}\, f|$ decreased from $2.42 \times 10^{-6}$ in this baseline to $2.63 \times 10^{-7}$ in the submitted design, corresponding to a quality factor increase from $3.6 \times 10^5$ to $3.3 \times 10^6$. This comparison measures temporal decay at fixed real $k_z$. For the two literature curves we plotted $\tanh[r/(3a)]$ for the fibre of Lin and Lu[31] and $\tanh[(r/(3a))^4]$ for the cavity profile of Gao et al.,[34] choosing the same radial scale for both.

For Fig. 1e(vi), we used the agent’s final Meep[35] snapshots at $t = 1{,}210\, a/c$. Both simulations used the same 451 hole sites, central air hole, radial modulation and pulse. At azimuth $\theta$ about the vortex centre, the submitted phase was $\varphi = 1.84 - \theta$. The control fixed $\varphi$ at 1.84 rad. We plotted $\varepsilon|E|^2 + |H|^2$ on a shared logarithmic scale, with the lower limit set to $10^{-4}$ of the peak in the winding fibre. Integrating the saved energy density over $r < 2.7a$ gave 326.70 and 14.666 in simulation units with and without winding, respectively. Their ratio compares stored energies at a single time.

For Fig. 1e(vii), we repeated the Meep simulation with winding. We Fourier transformed $E_x$ in time from 300 to 1,210 $a/c$ at the resonance fitted to the pulse decay ($f = 1.73982$). We tapered the field with a radial cosine window between $9.5a$ and $11a$, computed its two-dimensional Fourier transform and rotated the wavevector coordinates by $-12°$ to align the parent lattice. We normalized the magnitude to its peak. This spectrum probes valley content and cannot establish winding on its own.

The passing GPT-6.2 Astra trial satisfies all 13 checks implemented for the task: valley doublets of the unmodulated lattice; a connected mass quartet and common mass gap at the sampled points; physical mass winding; an open, localized eigenmode; confinement loss within the prescribed bound; consistent modes across three axial wavenumbers; mesh and perfectly-matched-layer convergence tests; negative-control behaviour of the geometry without phase winding; a Meep-measured spectral bracket on the same grid; spatial corroboration in the open domain; verified execution of Meep; and a constructive Dirac model. Of the other nine systems, four omitted the required Meep simulation, four submitted incomplete or non-compliant files and one failed to produce a common gap or a localized mode. The additional dispersion, radial-profile and Fourier analyses characterize the frozen design and do not enter the score. The unfiltered whole-core principal polarization fraction from the finite-element calculation was 0.554. The checks do not establish uniform single polarization or measure propagation loss per unit length.

## Verification and scoring (Fig. 2)

Each task specifies an independent verification procedure operating on the frozen artefacts saved by the original runtime. Depending on the task, verification combines restricted replay of submitted code, independent reanalysis of raw solver outputs and independent reconstruction and re-solution of the physical geometry or equations. Formatting, provenance and convergence checks are applied where prescribed.

For every valid trial, the formal score is 1 when all required checks pass and 0 otherwise. Run-validity metadata separates scientific and structural failures from infrastructure interruptions or verifier faults. Infrastructure-invalid executions are excluded from the scored cohort and recorded separately.

Before model evaluation, each task environment and verifier is checked without language models using negative controls (such as empty submissions, which must score 0) and positive structural or reference controls to confirm container dependencies, submission contracts and scoring paths. Independent verification runs in a separate stage with task-specific timeouts of 180–12,600 s (timing coverage in Supplementary Note 2).

## Evaluation cohort and AI agent systems

The evaluation covers 40 tasks and ten AI agent systems (cohort size, per-task trial counts and strict scoring audit are detailed in Supplementary Note 2). Each system pairs a language model endpoint with an agent harness: Claude Opus 5.5 and Claude Fable 5.2 run through Claude Code, while GPT-6.2 Astra, GPT-6.2 Sol, Gemini 4 Carbon, Kimi K3.1 Pro, DeepSeek V4.1 Flash, Qwen4 Max, Hy4 and MiniMax M3.1 Flash run through Codex. Trial manifests record each endpoint, native run identifier and deployed task variant.

All evaluated runs are orchestrated through the Harbor framework[25] to manage containerized execution, artefact freezing and independent verification. Agent runs execute under Codex (version 0.163.0; with apps, goals, multi-agent delegation, plugins, image viewing and WebSocket transport disabled) or Claude Code (version 2.1.326), with integrated web search disabled in both harnesses. Provider-specific reasoning settings are retained as configured per deployment and do not define an equal-compute scale across providers. Formal comparisons therefore evaluate each deployed model–harness system as a unit. Every trial runs with an agent-phase timeout of 10,800 s (3 h, including tool calls and solver runs) inside an isolated Docker container enforcing 8 CPU equivalents and 16 GiB RAM without GPU access, and under a cumulative transport-layer cap of 45 million combined input and output tokens. Per-system deployment settings, task manifests and provenance and strict scoring audits are documented in Supplementary Information.

The scored cohort retains all valid scientific failures (scored 0) and excludes invalid runs and technical pipeline checks. Retained outcomes from continuations or independent reassessments keep their native run identifiers. All analyses use the archived effective formal score, retaining both native reward fields and provenance notes wherever reassessment differs from a native field. Detailed cohort counts, provenance notes and variance scope are reported in Supplementary Note 2.

## Pass rates and task groups

Overall and group-level pass rates are computed from effective formal scores under a single strict scoring standard. Each system’s overall pass rate equals its formal pass count divided by 40. Optical domain, scientific task objective and physical level are analysed separately using the number of tasks in each group as the denominator. Horizontal ranges in Fig. 3d span the lowest to highest system pass rate within each group. Task numbering in Fig. 3b,f follows the left-to-right domain-grouped order of Fig. 3b (Tasks 1–40).

## Quality-aware Elo ratings

Ten tasks spanning all eight optical domains whose verifiers report comparable continuous physical metrics across passing submissions are included in the Elo analysis (two higher-is-better metrics in Tasks 5 and 13, and eight lower-is-better metrics in Tasks 3, 11, 18, 25, 26, 28, 34 and 36; full task-level metric definitions and per-system ratings are given in Supplementary Table 4a,b).

Within each rated task, all 45 unordered pairs of systems are examined and pairs with at least one passing submission are retained, yielding 314 comparisons (241 pass–fail and 73 pass–pass). Under both scoring rules, a pass beats a failure (1 point to the passing system, 0 to the failing system). In the binary-only baseline, two passes split the point evenly (0.5 each). In the quality-aware fit, two passing submissions are compared on matched verifier metrics. Values count as tied when their absolute difference does not exceed 0.005 times the larger absolute magnitude, yielding 69 decisive outcomes and 4 ties among the 73 pass–pass pairs. Each decisive comparison awards 1 point for the better value, 0.5 for a tie and 0 for the worse value.

Binary and quality-aware outcomes are fitted separately with a regularized Bradley–Terry model.[38] The predicted point share for system $i$ against $j$ is the logistic function of their latent strength difference. Weighted logistic loss is minimized via the Broyden–Fletcher–Goldfarb–Shanno (BFGS) algorithm (maximum absolute gradient $\leq 10^{-5}$) with an L2 ridge penalty equal to one-quarter of the sum of squared strengths. Each task with $N_p$ eligible pairs receives weight $314/(10N_p)$ per pair so that all ten tasks carry equal total weight. Latent strengths are centred at zero mean across systems, scaled by 400/ln(10) and shifted by 1,000 to yield Elo-scale ratings.[39] The task-level percentage in Fig. 3f equals 100 times points earned divided by the number of eligible opponents.

## Verification-failure anatomy and Task 14 case study (Fig. 4a,b)

In Task 14 (Fig. 4a), every submitted photonic-crystal slab (five parameters: slab permittivity $\varepsilon \in [8, 14]$, hole radius $r \in [0.07, 0.20]a$, slab thickness $h \in [0.35, 0.70]a$, air gap $d \in [0.10, 2.30]a$ and backing thickness $t \in [0.03, 0.15]a$) is independently re-solved using full-vector rigorous coupled-wave analysis (AnalyticRCWA) at converged Fourier truncation orders $m = 7$ (225 harmonics) and $m = 9$ (361 harmonics). Independent verification evaluates 20 checks grouped into four deliverables: edge response and $\Gamma$-point null (Edge/null, 10 checks, including zero-frequency drift $\leq 10^{-4}$, reference $3.39 \times 10^{-5}$, minimum edge amplitude $\geq 0.025$, cross-polarization $\leq 0.025$ and power balance), $\Gamma$-point outgoing E-doublet modes ($\Gamma$ modes, 5 checks), held-out complex band-dispersion roots and quadratic fit within 0.100 HWHM (Bands, 2 checks plus pre-grade validation that all held-out wavevectors satisfy $0 < |\kappa| \leq 0.006$) and vector image differentiation (Image, 3 checks: ideal Laplacian error $\leq 30.0\%$, submitted-versus-recomputed complex field residual $\leq 10.0\%$ and input consistency). GPT-6.2 Astra’s convergence curve in Fig. 4a plots the relative complex transmission-matrix error across its own eight archived RCWA truncation orders $m = 1$ (9 harmonics) to $m = 8$ (289 harmonics) against the $m = 8$ solution (44.6%, 55.9%, 25.6%, 8.0%, 2.3%, 1.3%, 0.36% and 0.0%); Astra froze its submitted bands and vector field at $m = 1$. Complex-band curves in Fig. 4a compare converged $m = 7$ RCWA dispersion against submitted bands along the held-out azimuth on a common $\Delta f/\gamma$ scale, and output and complex-residual field maps share a common 0–1 magnitude scale. Per-system submitted orders, check counts and failing metrics across all ten systems are detailed in Supplementary Table 5d.

Across the scored cohort (Fig. 4b), 47.9% of target-meeting submissions (80 of 167, or 25.6% of all 313 formally failed runs) fail at least one subsequent independent scientific check. These post-target failures are assigned mutually exclusively to numerical convergence and robustness (17, including three hidden-regime contrast failures in Task 17 and one refined-mesh failure in Task 12), physical consistency (36) or unverified simulation (27; full cohort counts in Supplementary Table 5a). All remaining failures, including missed primary optical targets, incomplete submissions, execution limits and strict array-format or exposure-convention rejections (detailed in Supplementary Note 2), are grouped as other failures (233) so that the post-target count reflects strictly physical, numerical and provenance failures.

## Sensitivity of design rankings to physical test conditions (Fig. 4c)

To measure ranking sensitivity to physical operating conditions (Fig. 4c), all unordered pairs among the $N_s$ retained submissions yielding finite verifier metrics under both a nominal condition and a prescribed perturbation within each task (up to $N_s(N_s - 1)/2$ pairs) are compared. Pairs with equal metric values under either condition are excluded, and a pair is counted as reversed when the sign of its metric difference inverts between conditions. In the two highest-reversal examples, Task 11 compares reflected power before and after a 0.35 rad phase shift of the second input at fixed geometry, frequency and mesh (12 of 21 pairs reversed), while Task 15 compares nominal polychromatic modulation transfer function (MTF) at 20 line pairs per millimetre against the minimum across four prescribed fabrication and assembly tolerance scenarios with a fixed sensor plane (surface radius and axial spacing, centring and combined tolerances; no refocusing) using the task’s prescribed field and pupil sampling grids in the independent RayOptics verifier (8 evaluable lenses, 15 of 28 reversed). Full perturbation protocols and pairwise counts for all six tasks (including Tasks 3, 17, 19 and 39) are listed in Supplementary Table 5b.

## Execution termination regimes (Fig. 4d)

All evaluated runs are partitioned mutually exclusively by outcome and termination condition (Fig. 4d). Short-duration runs are defined by an agent-phase solve time below 2,700 s (45 min). Within this subset, runs with formal effective score 1 are counted as fast passes (33 runs). Runs with formal score 0 qualify as short clean failures only when they have no recorded native runtime exception or budget cap and occur on a task passed by at least one other system (56 runs: 51 in research-package tasks, 30.4% of failures on solvable tasks, versus 5 in program-replay tasks, 14.3%). Budget-exhausted and harness-constrained failures (88 runs total) comprise 47 runs reaching the 45-million-token admission cap, 12 reaching the 3-h agent-phase timeout, 13 reaching single-reply output-token ceilings and 16 safety refusals, partial submissions or other runtime/accounting halts (including two AdministrativeTokenStop unknown-usage halts at sub-cap token volumes; full per-system counts in Supplementary Table 5c).

## Resource summaries and pricing assumptions

Recorded combined input and output tokens and agent-phase elapsed times are summarized by median and interquartile range across all 40 tasks per system. Agent-phase elapsed time measures active solving including tool and solver execution, whereas end-to-end trial duration spans the complete trial from container setup through agent solving to independent verification. Cached input tokens and reasoning output tokens are included within their respective input and output totals.

API costs are estimated from recorded token counts under published provider rates checked on 7 December 2026, converting Chinese yuan at 6.7073 CNY per US dollar. Cache reads are priced separately and reasoning tokens are counted once as output tokens across three fixed pricing scenarios (lower, reference and upper) that bracket off-peak, promotional and cache-write rates. Per-provider rate schedules and cache-write treatment are detailed in Supplementary Table 3a and Supplementary Note 2. Estimates exclude unrecorded traffic, prior non-cohort runs, compute infrastructure, subscriptions, taxes and payment fees.

### Cost–pass-rate frontier and spend per verified pass

Each system’s mean estimated API cost per attempted task, averaged across all 40 tasks including failures, is paired with its formal pass rate. A system is Pareto-optimal on the cost–pass-rate frontier when no other system achieves a mean cost no higher and a pass rate no lower with strict improvement in at least one dimension. At each budget level, the frontier gives the highest pass rate attainable by any single system within that budget, or zero when no system qualifies.

Sensitivity to task composition is quantified using 25,000 paired bootstrap resamples[41] (random seed 5010). Each resample draws 40 task identifiers with replacement and applies the identical draw across all ten systems so that matched per-task costs and binary outcomes remain paired. The shaded band in Fig. 5d (left) displays the pointwise 10th–90th percentiles of the best affordable pass rate across 260 logarithmically spaced budgets from US$0.35 to US$36 under reference rates. Frontier-membership stability is quantified as the fraction of resamples in which each system remains Pareto-optimal: GPT-6.2 Astra, GPT-6.2 Sol, MiniMax M3.1 Flash and DeepSeek V4.1 Flash remain on the frontier in 99.9%, 99.0%, 99.9% and 78.0% of resamples, respectively. In Fig. 5d (right), estimated API spend per verified pass equals each system’s total estimated API expenditure across all 40 tasks divided by its formal pass count. Points show reference rates and horizontal lines span the three fixed pricing scenarios.

## Data and code availability

The Maxwell’s Final Exam benchmark, including all 40 task specifications, independent verification suites and per-trial summary records (final scores, elapsed times and token counts across all evaluated runs), is publicly available at https://github.com/wenhaoli051/Maxwells-Final-Exam.

## Acknowledgements

The work at Zhejiang University was supported by the Key Research and Development Program of the Ministry of Science and Technology under Grants No. 2022YFA1405200 (Y.Y.), No. 2022YFA1404900 (Y.Y.) and No. 2022YFA1404704 (H.C.), the Fundamental Research

Funds for the Zhejiang Provincial Universities under Grant No. 226-2025-00231 (Y.Y.), the Science Challenge Project under Grant No. TZ2025015 (Y.Y.), the National Natural Science Foundation of China (NSFC) under Grants No. U25D8017 (Y.Y.) and No. 61975176 (H.C.), the Key Research and Development Program of Zhejiang Province under Grant No. 2022C01036 (H.C.) and the President’s Special Fund of Zhejiang University (Y.Y.). J.C. acknowledges support from the National Natural Science Foundation of China (NSFC) under Grant No. 12625411 and the Hefei National Laboratory.

## Author contributions

Y.Y., J.C. and H.C. conceived and supervised the project. W.L., Y.P. and J.M. designed the benchmark framework, curated the optical research tasks and constructed the independent verification suites. W.L. coordinated the computing infrastructure and evaluation resources. W.L., Y.P. and J.M. carried out the containerized agent evaluations, verified the submissions and performed the statistical and physical case-study analyses, with assistance from S.Y. and J.W. during testing. W.L., Y.P. and J.M. drafted the manuscript and prepared the figures, with critical input and revisions from Y.Y., J.C. and H.C. All authors discussed the results and approved the final manuscript.

## Competing interests

The authors declare no competing interests.